%% file: complete.tex
\documentclass[aps,prl,reprint,superscriptaddress,longbibliography,notitlepage,nofootinbib,nobibnotes,floatfix]{revtex4-2}
\input{macros}
\hypersetup{pdftitle={Loss and Recovery of Topological Information in a Four-Copy Probe},pdfauthor={Yi Liang and Chen Qian}}
\newcommand{\SMref}{}
\newcommand{\spatialcube}{Fig.~\ref{fig:cuts}(a)}
\begin{document}
\title{\papertitle}
\input{author}
\begin{abstract}
\input{abstract}
\end{abstract}
\maketitle
\input{opening}
\input{signal}
\input{recovery}
\input{discussion}

\mainheading{AI Use Disclosure}We used OpenAI Codex (GPT-6.2 Sol) to refine the exposition and organize the relevant literature. We checked the interpretation of the results, the citations, and the final text and take full responsibility for the manuscript.

\mainheading{Data Availability}The code and data for the table in Sec.~S6.3 are available on Zenodo~\cite{LiangQian2026ContinuousControls}.

\clearpage
\section*{Supplemental Material}
\input{supplement}

\bibliography{references}
\end{document}

%% file: macros.tex
\usepackage{amsmath,amssymb,graphicx,booktabs}
\usepackage[T1]{fontenc}
\usepackage{newtxtext,newtxmath,bm}
\usepackage{microtype}
\usepackage{xcolor}
\definecolor{linkblue}{HTML}{064D79}
\usepackage[colorlinks=true,linkcolor=linkblue,citecolor=linkblue,urlcolor=linkblue]{hyperref}
\newcommand{\Ket}[1]{\lvert #1\rangle}
\newcommand{\Bra}[1]{\langle #1\rvert}

\newcommand{\Tr}{\operatorname{Tr}}

\providecommand{\mainheading}[1]{\par\emph{#1.---}}
\newcommand{\papertitle}{Loss and Recovery of Topological Information in a Four-Copy Probe}
\allowdisplaybreaks[2]

%% file: author.tex
\author{Yi Liang}
\thanks{ORCID: \href{https://orcid.org/0009-0006-3168-972X}{0009-0006-3168-972X}}
\affiliation{Independent Researcher, Beijing, China}
\author{Chen Qian}
\email[Contact author: ]{qianchen@baqis.ac.cn}
\thanks{ORCID: \href{https://orcid.org/0000-0002-3851-7713}{0000-0002-3851-7713}}
\affiliation{Beijing Academy of Quantum Information Sciences, Beijing, China}

%% file: abstract.tex
Short-range entanglement can erase the distinction between two topological phases in a four-copy interference experiment. In a two-dimensional spin model, we apply the same shallow circuit of symmetric local gates to fixed points in different symmetry-protected phases. Neither phase changes, yet every four-copy measurement generated by copy permutations and symmetry operations applied uniformly within each of six fixed regions gives identical statistics. We recover distinguishability even when such a circuit is unknown. Knowing only depth and range bounds, we draw a fixed number of random symmetric local gates per batch in patches straddling region boundaries. We apply the same gates to the four fresh copies in each batch. On sufficiently large lattices a fixed binary test then beats guessing for every allowed preparation. At this budget the optimal worst-case batch count for reliable regional discrimination grows exponentially with interface length when only classical memory passes between batches.

%% file: opening.tex
Topological information can be extracted by quantum measurements. For two-dimensional symmetry-protected topological (SPT) phases, Sohal, Levin, and Verresen proposed measuring the response to a symmetry flux via a four-copy interferometric overlap~\cite{Arxiv2607_12023}. At the two fixed points considered here, the magnitude of the signal decays exponentially as the measurement regions grow, yet its argument gives the topological response exactly.

A topological response characterizes an entire phase of matter, whereas an interferometric overlap probes the entanglement structure of a specific state. Within a given SPT phase, a finite-depth circuit of symmetric local gates can substantially reorganize short-range entanglement~\cite{ChenGuWen2010LocalUnitary,ChenGuLiuWen2013GroupCohomology}. If this rearrangement affects only the magnitude of a nonzero signal, its phase still gives the response.

We show that short-range entanglement can shift the measured phase all the way to the quantized value of a different SPT phase. In a two-dimensional spin system with $\mathbb Z_3^3$ symmetry, we construct a depth-four circuit of bounded-range symmetric many-body gates that shifts the interference phase from $120^\circ$ to $-120^\circ$ without changing the topological response.

The signal magnitude still distinguishes the altered state from the opposite fixed point. A second circuit removes even this distinction. Fix six macroscopic regions [Fig.~\ref{fig:arms}(a)]. In each we can permute the four copies and choose a symmetry shift for each copy, acting uniformly throughout the region. We apply the same shallow circuit of symmetric local gates to both fixed points and obtain identical statistics for every measurement whose effects lie in the linear span of products of these operations. With only classical memory between batches of four fresh copies, even choosing each measurement in light of all previous outcomes cannot distinguish these states.

We restore distinguishability by adding local controls across the interfaces before readout. Suppose either fixed point has undergone an unknown circuit of symmetric local gates, fixed before we draw the controls. Knowing only depth and range bounds, we draw fresh random symmetric gates for each batch and apply them identically to all four copies. On sufficiently large lattices, a fixed number of gates per copy gives a strictly positive worst-case advantage over guessing. Yet with regional readout and only classical memory between batches, the worst-case cost of reliable discrimination remains exponential in the interface length.

%% file: signal.tex
\begin{figure*}[t]
\centering
\includegraphics[width=\textwidth]{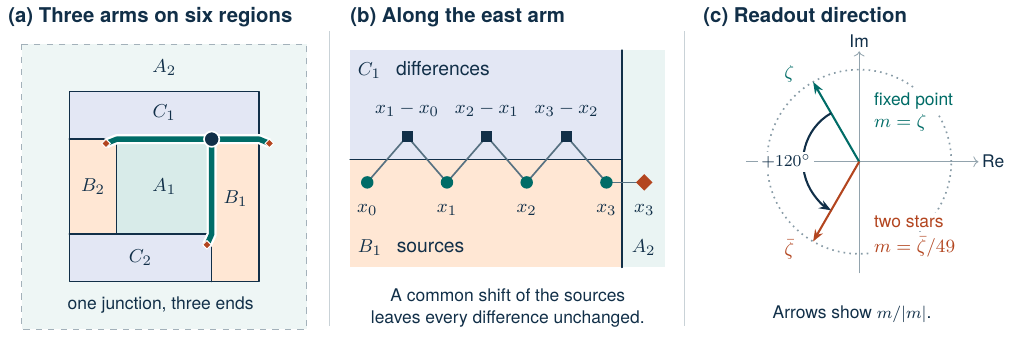}
\caption{Exact phase error generated by short-range entanglement. (a) Each star consists of three arms meeting at a central junction in $A_1,B_1,C_1$ and terminating in $A_2,B_2,C_2$. (b) Circles mark source labels, squares store nearest-neighbor differences, and the diamond holds a copy of the final label; lengthening the arms requires no increase in circuit depth. (c) Placing two stars on the same lattice rotates the argument of $m$ by $120^\circ$ (radii shown normalized).}
\label{fig:arms}
\end{figure*}

\mainheading{The response and the probe}
In one dimension, symmetry can act projectively at the edge of an SPT phase~\cite{ChenGuWen2011GappedSymmetric,SchuchPerezGarciaCirac2011Phases}. Nonlocal order parameters detect this edge action~\cite{PerezGarciaEtAl2008StringOrder,PollmannTurner2012Detection,HaegemanPerezGarciaCiracSchuch2012}. In two dimensions, the symmetry-protected topological phases studied here host an analogous projective action at a symmetry flux defect. Let $g,h,k\in G=\mathbb Z_3^3$. Although $h$ and $k$ commute globally, their actions localized around a $g$ flux acquire a relative phase when applied in opposite orders~\cite{LevinGu2012BraidingSPT,Zaletel2014Detecting2DSPT,WangLevin2015GaugeInvariants,BultinckEtAl2018GlobalAnomaly}. This projective commutator defines the Type-III response. We work with the two group-cohomology fixed points $\Ket{\Phi_p}$ ($p=\pm1$), whose responses are complex conjugates. With the orientation fixed in Sec.~S1\SMref, an arbitrary ordered triple yields
\begin{equation}
 \chi_p(g,h,k)=\zeta^{p\Delta},\quad
 \zeta=e^{2\pi i/3},\quad\Delta=\det[g\ h\ k],
 \label{eq:target}
\end{equation}
where the columns list coordinates modulo three in the ordered generator basis $(e_z,e_x,e_y)$. Unless stated otherwise, we evaluate the basis triple ($\Delta=1$).

Partial rotations alone need not distinguish all Type-III responses~\cite{TurzilloManjunathGarreRubio2025PartialSymmetries}. Permuting copies lets us measure nonlinear functions of a state~\cite{EkertEtAl2002Nonlinear,LeiferLindenWinter2004Polynomial}. To simulate flux insertion, the four-copy probe~\cite{Arxiv2607_12023} combines multipartite permutation overlaps~\cite{GaddeKrishnaSharma2022MultiEntropy,LiuZhangOhyama2025EtAl,DelZottoGaddePutrov2026} with regional symmetry twists. Consider a periodic $12L\times12L$ square lattice of integer linear scale $L$, partitioned into six regions as in Fig.~\ref{fig:arms}(a), with four identical copies numbered $1$ through $4$. Let $P$ be the regional permutation that acts trivially on both $A$ regions, swaps copies $(13)(24)$ in both $B$ regions, and swaps $(12)(34)$ in both $C$ regions. Let $U$ be the twist that applies $g,h,k$ in $A_1,B_1,C_1$, respectively, with copy signs $(+,-,-,+)$, $(+,+,-,-)$, and $(+,-,+,-)$, where a minus sign denotes the inverse. On four copies of a pure state we define
\begin{equation}
 s=\langle P\rangle,\qquad \Omega=\langle PU\rangle,\qquad
 m=\Omega/s .
 \label{eq:ratio}
\end{equation}
\begingroup\clubpenalty=10000
The reference $s>0$ measures the loss of overlap due to exchanging spins entangled across a cut. At the fixed points this loss is common to both signals: $s=27^{-112L}$ and $\Omega=\chi_p s$. Thus $m=\chi_p$ even as both signals vanish exponentially.\par\endgroup

\mainheading{A false phase reading}
Local entanglement along a cut can add spurious terms~\cite{ZouHaah2016,WilliamsonDuaCheng2019,KatoBrandao2020SpuriousBoundary,KimLevinLin2023EtAl} to the topological entanglement entropy~\cite{KitaevPreskill2006,LevinWen2006}. Gass and Levin found a nonzero modular commutator at zero chiral central charge~\cite{Arxiv2405_15892}. For strange correlators, even the choice of reference state can produce a spurious signal~\cite{GaoZhangLiuYe2026SpuriousStrange}. For the four-copy probe, Sohal, Levin, and Verresen~\cite{Arxiv2607_12023} proved that an independent symmetric pure factor meeting at most five regions multiplies $\Omega$ by a nonnegative real number. They noted that a tuned factor spanning all six might change the phase. We construct one using a shallow symmetric circuit.

Our factor, a three-arm star, joins three chains at a junction of $A_1,B_1,C_1$. Their ends lie in $A_2,B_2,C_2$, respectively. Along the east arm [Fig.~\ref{fig:arms}(b)], source registers in $B_1$ hold two-bit labels $x_0,\ldots,x_N$ along $N$ links, record registers in $C_1$ store the bitwise modulo-two differences $x_{j+1}-x_j$, and an end register in $A_2$ holds a copy of $x_N$. Here $x_0$ is the junction label. In output copy $1$, the permutation $P$ draws the sources from copy $3$ and the differences from copy $2$. For a configuration to contribute to the untwisted overlap, every link must match, forcing
\begin{equation}
 x_j^{(3)}-x_j^{(2)}=x_0^{(3)}-x_0^{(2)}
 \quad(0\le j\le N).
 \label{eq:offset}
\end{equation}
The remote end in $A_2$ thus constrains the labels at the junction. No gate ever propagates a label down the chain; the constraint arises purely because local records must match simultaneously across all four copies inside the overlap.

We build the star directly on the original spins for $L\ge64$ without adding ancillas. Each plaquette repeats the same group label $a$ at its four corners. In layer one, a symmetric unitary acting on two corners within a single region maps $\Ket{a,a}$ to $\Ket{+,a}$, where $\Ket{+}$ is the uniform superposition over $G$. Applied identically across all four copies, this layer commutes with the readout; each released $\Ket{+}$ register contributes unity to both overlaps, preserving the fixed-point signal on the remaining spins. Preparing an independent symmetric factor $D$ on the released registers therefore multiplies $m$ by $m(D)$.

Layer two prepares the coherent sources and rotates each pair of uniform record registers into an encoded blank. We encode the labels $0,1,2,3$ so that each of the three basis generators fixes $0$ and acts by the cycle $(132)$. At the junction, the three initial labels occupy an equal-weight superposition of $111,123,132$ and their simultaneous cyclic relabelings, with amplitude phases $0$, $40^\circ$, and $80^\circ$ on the three orbits, respectively. The remaining sources are independent uniform superpositions. Layers three and four add the right source and subtract the left at each record, copying the final label in the fourth layer. Gate arity and diameter stay bounded independent of $L$.

Global translations of the kets and bras move the twists to the arm ends. The arm interiors give every compatible junction configuration the same multiplicity. Fix the triple in copy $1$. Requiring all four input and four output triples to lie in the nine-term support leaves one step modulo three on each arm (Sec.~S2.3). Label the steps $u,v,w$ by the ends $A_2,B_2,C_2$, in cyclic order.

On the east arm the step is $u$, preceded by $w$. Write $T=(123)$ for the inverse generator action. Starting with label $x$ in copy $1$, the junction labels are $x,T^{u-w}x,T^u x,T^{-w}x$. Copies $1$ and $4$ have bitwise difference $d=x-T^{-w}x$, nonzero precisely when $w\ne0$. Copies $3$ and $2$ have difference $T^u d$. Both differences persist to the end.

Without twists the end requires $T^u d=d$. Since $T$ fixes no nonzero difference, $w\ne0$ forces $u=0$. Applying this rule cyclically leaves at most one nonzero step. All $1+3\times2=7$ assignments contribute $1$ because a zero step pairs the input and output phases.

\begin{samepage}Copies $1$ and $4$ carry positive twists in $A_1$. Moving these twists to $A_2$ applies the inverse $T$, so $T^u d=Td$. A nonzero step now forces the next to be $1$. Only $(0,0,0)$ and $(1,1,1)$ survive, contributing $1$ and $\zeta$. For three unit steps starting from $111$, the input phases sum to $240^\circ$ and the output phases to $120^\circ$. Summing over the nine initial triples and using two stars gives
\begin{equation}
 m(D)=\frac{9+9\zeta}{63}=\frac{e^{i\pi/3}}7,\qquad
 m=\zeta\,m(D)^2=\frac{\bar\zeta}{49}.
 \label{eq:error}
\end{equation}
All three cyclic orders of the generators return this same false phase: $-120^\circ$ instead of $+120^\circ$. Greater precision would only establish the wrong angle more accurately.
\end{samepage}

Small junction-phase changes preserve the wrong sign of $\operatorname{Im}m$, but a fixed weak bias on a positive density of arm sources eventually restores the correct sign (Sec.~S6.1). A single inhomogeneous circuit can give both angles along different sequences of growing regions (Sec.~S2.4).

\mainheading{Indistinguishable states}
The modulus in Eq.~\eqref{eq:error} still distinguishes the altered state from $\Ket{\Phi_-}$: $1/49$ instead of $1$. Yet at fixed $P$, different preparations of the two fixed points can give identical nonzero overlaps for all $27^3$ ordered triples, including the reference (Sec.~S3.1).

Does varying the permutations guarantee distinguishability? In each region a word $W$ shifts each copy by its own symmetry element and then permutes the copies. These operations are uniform within a region but chosen independently across regions. In this restricted measurement setting~\cite{MatthewsWehnerWinter2009Restricted} we allow every effect $0\le E\le I$ in the complex span $\mathcal A$ of these words.

For this entire measurement class, we give a separate construction in which the \emph{same} symmetric circuit acts on both fixed points. The resulting states $\rho_p$ satisfy
\begin{equation}
 \Tr(E\rho_+^{\otimes4})=\Tr(E\rho_-^{\otimes4})
 \quad\text{for every } E\in\mathcal A ,
 \label{eq:blind}
\end{equation}
because every distinguishing overlap is driven to zero.

To see which words can distinguish the bare fixed points, view the six regions as faces of a cube and their eight junctions as its vertices [Fig.~\ref{fig:cuts}(a)]. At each junction, the three incident regions must agree on the output label of a shared plaquette. For $r$ copies and one group coordinate, the same input and output vectors $X,Y\in\mathbb F_3^r$ must therefore satisfy
\[
 Y=P_iX+b_i
\]
for each incident region $i$, with permutation matrix $P_i$ and output-side shift $b_i$. Let $q$ be the dimension of the space of shifts compatible at all eight vertices, modulo global translations of individual kets and bras. The phase exponent is alternating and trilinear in the three vectors selected in this space by the three group coordinates. A nonzero exponent requires three independent vectors ($q\ge3$), whereas the junction constraints give $q\le r-1$ (Sec.~S3.2), so four copies are necessary and sufficient to distinguish the bare fixed points with these regional operations alone.

Global translations set the shifts at one corner to zero. Counting the shifts allowed on each new face across a shared edge and averaging over starting corners gives the upper bound. At four copies a nonzero exponent requires saturation ($q=3$) and forces adjacent faces to differ by double transpositions and opposite faces to agree (Sec.~S3.2). Relabeling to make $A$ idle leaves three choices for $B$ and two for $C$. Every distinguishing word thus reduces by relabeling and global translations to $PU$ for a standard twist triple with $\Delta\ne0$.

The release gates commute with every $W$. The same independent factor $D$ on the released spins thus multiplies both fixed-point expectations by $\langle W\rangle_D$ (Sec.~S2), preserving equality whenever it held. For the remaining words we arrange for the multiplier to vanish. We pair two stars and superpose three equal-amplitude branches, conjugating neither, one, or both sets of junction amplitudes. A common flag stored in all three central regions must match along $(13)(24)$ and $(12)(34)$, locking all four copies to one branch. When all three twists act nontrivially in the chosen encoding, one star has ratio $z=e^{\pm i\pi/3}/7$. The three equally weighted branches then cancel: $z^2+|z|^2+\bar z^2=(1+\zeta+\bar\zeta)/49=0$. Eight encodings cover all independent triples (Sec.~S3). Linearity gives Eq.~\eqref{eq:blind}, so the conditional distributions agree after every classical history.

%% file: recovery.tex
\begin{figure}[t]
\centering
\includegraphics[width=\columnwidth]{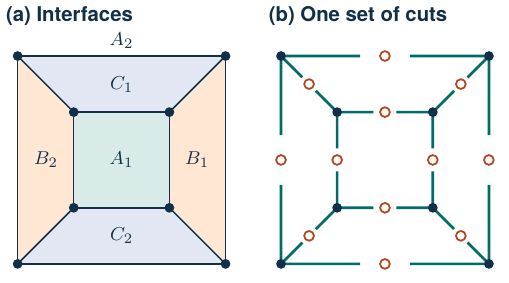}
\caption{(a) The twelve interfaces form the edges of a cube, with the six regions as faces and eight junctions as vertices. (b) One group of bounded control patches (circles). Exact cancellation in all twelve patches isolates the junctions without cutting the sample.}
\label{fig:cuts}
\end{figure}

\mainheading{Restoring distinguishability}
For the pair in Eq.~\eqref{eq:blind}, one layer of local symmetric gates before readout achieves what repetition of the regional measurement cannot. Add the source $x_0$ back into the first difference $x_1-x_0$ on each arm. That record now depends on $x_1$ alone. The rest of the chain must still match, but the offset constraint no longer reaches the junction. Across all eight pairs of three-arm factors, this explicit repair uses 48 gates per copy. Each severed piece then touches at most one region of each letter, so global symmetry translations on each replica remove all of its twists. The full table of ratios is thus restored even though nearly all of the arm records remain intact.

The 48 gates separate the junctions. The same separation is possible even without recognizable records. For either fixed point, let $V$ be an unknown circuit with known depth and range bounds, fixed before we draw any controls. Each gate commutes with the symmetry on its support.

\begin{samepage}For sufficiently large $L$, random symmetric controls on a bounded number of sites per copy restore a strictly positive worst-case advantage over guessing.
\end{samepage}

Intraregion gates outside the backward light cones of crossing gates cancel from the overlap. A sufficiently wide gap across each remaining interface strip [Fig.~\ref{fig:cuts}(b)] separates the gates into clusters, each surrounded by regions incident on a single junction. A cluster may still be entangled with the bulk. To remove the twists, assign the junction's compatible ket and bra translations to every plaquette entering the phase terms near that cluster. These translations pass through its symmetric gates. The fixed-point phase is a sum over triangles. Each translation is constant on all triangles affected by one label change, so global symmetry preserves the increment. Elsewhere the increments cancel between ket and bra by replica permutation. The only phase left in the ratio is the fixed-point response: $\Omega=\chi_p s$ (Sec.~S4).

To open the gaps we would like to undo the gates of $V$ whose influence can reach them. We cover each layer with four staggered tilings of bounded blocks so every possible gate fits in a block. For each block whose light cone could reach a gap, we independently sample from a finite net of inverse gate layers (Sec.~S4). Only a bounded number of blocks are needed for twelve gaps. Thus for any fixed $V$ the probability of approximating every required block inverse within operator norm $\eta$ is at least $\delta>0$, independent of $L$. We try $K$ groups separated beyond their light cones. Reversing the layer order keeps other controls out of each local cancellation. For $V=V_2V_1$ and $R=R_1R_2$,
\begin{equation}
 R_1R_2 V_2 V_1=(R_1V_1)V_1^\dagger(R_2V_2)V_1 .
\end{equation}
Conjugation by $V_1$ can enlarge the support of each residual gate in $R_2V_2$ without depending on $R_1$, and the same prefix argument holds at any fixed depth.

An absolute error of order $\eta$ could overwhelm even the fixed-point reference. For the controlled signals $\Omega_R,s_R$, one successful group suffices for a relative bound:
\begin{equation}
 |\Omega_R-\chi_p s_R|\le C\eta s_R
 \label{eq:relative}
\end{equation}
with $C$ independent of $L$ and $K$. Replacing one successful group's controls by exact inverses acts on the output by a unitary of bounded support within $O(\eta)$ of the identity. The overlap error expands into a bounded number of contractions with local unitary insertions and coefficients of order $\eta$. On the cube formed by four kets and four bras, reflection bounds each contraction in magnitude by $s_R$ (Sec.~S4).

Each batch receives a fresh control $R$, identical on all four copies. Combining the regional outcomes classically gives a $\pm1$ guess for $p$ with mean $\operatorname{Im}\Omega_R$ given $R$ (Sec.~S5.1). We neither measure $s_R$ nor identify a successful group. Since $\mathbb E s_R>0$, the sign of the mean output is the sign of the imaginary part of
\begin{equation}
 \frac{\mathbb E\Omega_R}{\mathbb E s_R}
 =\frac{\mathbb E(s_R m_R)}{\mathbb E s_R},
 \quad m_R=\Omega_R/s_R .
 \label{eq:average}
\end{equation}
Rare failures could skew this reference-weighted average if they produced far larger values of $s_R$. Yet the same reflection bound restricts the change in $s_R$ from replacing one group to a fixed multiplicative factor, so even under the weighting in Eq.~\eqref{eq:average}, each group retains a conditional success probability at least $\delta'>0$ given all others. Since $|m_R|\le1$, the ratio of means differs from $\chi_p$ by at most $C\eta+2(1-\delta')^K$. Choosing $\eta$ first and then $K$ makes this bias arbitrarily small, with neither parameter scaling with $L$.

\mainheading{Cost of discrimination}
For $\Delta=1$, $\operatorname{Im}\chi_p=p\sqrt3/2$. Bringing the ratio in Eq.~\eqref{eq:average} within $\sqrt3/4$ of $\chi_p$ gives $p\,\operatorname{Im}\mathbb E\Omega_R\ge(\sqrt3/4)\mathbb E s_R$. The probability of a correct guess is $(1+p\,\operatorname{Im}\mathbb E\Omega_R)/2$, so
\begin{equation}
 P_{\rm correct}\ge\tfrac12+\tfrac{\sqrt3}{8}\mathbb E s_R .
 \label{eq:adv}
\end{equation}
At a bare fixed point, $m=\chi_p$ exactly, yet the uncontrolled binary readout beats guessing by only $(\sqrt3/4)27^{-112L}$. Intraregion gates leave $s$ unchanged and each crossing gate can reduce it by at most a constant factor. With only $O(L)$ crossing gates in the preparation and controls, $\mathbb E s_R\ge\exp[-O(L)]$ uniformly. A majority vote over exponentially many independent batches suffices.

This exponential batch scaling is unavoidable even for the bare fixed points. Any common symmetric control touching $o(L)$ sites per copy leaves a macroscopic length of interface intact. Where neighboring permutations differ, independent copy labels must match up to translations at a number of untouched plaquettes proportional to $L$. This suppresses the overlap exponentially. If all permutations agree, unequal translations across any interface give zero; fully synchronized operations give one for both states. After projection onto the subspace invariant under synchronized regional operations, positivity bounds each expansion coefficient of an effect by its reference probability, giving a relative bound even for rare outcomes (Sec.~S5). For these regional measurements, a sufficiently large fixed control budget per copy, and only classical memory between batches, the minimum batch count $T$ at worst-case error at most $1/3$ satisfies $\log T=\Theta(L)$.

%% file: discussion.tex
\mainheading{Discussion}
Local controls need not disentangle the bulk: separating the junctions in the four-copy overlap suffices.

Site-resolved randomized measurements~\cite{ElbenVermerschRoosZoller2019RandomizedMeasurements,ElbenEtAl2020RandomizedTopologicalInvariants} and phase-recognition circuits~\cite{CongChoiLukin2019QCNN,LiuSmithKnapPollmann2023ModelIndependentQCNN,LakeBalasubramanianChoi2025PhaseRecognition} can probe correlations outside $\mathcal A$. Schuster et al.~\cite{SchusterEtAl2025Hardness} study how computation time grows with correlation range. Here we fix the preparation depth and range and count batches as the interface grows. Even at the bare fixed points, sparse controls leave long stretches of interface intact. Matching replicas there suppresses differences in outcome probabilities exponentially. Local control makes repetition useful by giving the bias a predictable sign, not by making it large.

%% file: supplement.tex
\setcounter{secnumdepth}{2}
\setcounter{equation}{0}
\setcounter{section}{0}
\setcounter{table}{0}
\renewcommand{\theequation}{S\arabic{equation}}
\renewcommand{\thesection}{S\arabic{section}}
\renewcommand{\thesubsection}{\thesection.\arabic{subsection}}
\renewcommand{\thetable}{S\arabic{table}}
\providecommand{\theHequation}{}
\providecommand{\theHsection}{}
\providecommand{\theHtable}{}
\renewcommand{\theHequation}{supp.\arabic{equation}}
\renewcommand{\theHsection}{supp.\arabic{section}}
\renewcommand{\theHtable}{supp.\arabic{table}}
\input{sm1}
\input{sm2}
\input{sm3}
\input{sm4}
\input{sm5}
\input{sm6}

%% file: sm1.tex
\section{States, symmetry and the oriented overlap}\label{supp:states}
\subsection{Physical dictionary}
We analyze $r$ identical copies of the system, setting $r=4$ for the experiment; regions sharing a letter constitute one party. All arithmetic in $G=(\mathbb Z_3)^3$ is carried out over $\mathbb F_3$ with component order $(z,x,y)$. The two symmetry-protected topological (SPT) classes $p=\pm1$ are represented by the normalized cocycle $\omega_p(u,v,w)=\zeta^{p u_z v_x w_y}$, with $\zeta=\exp(2\pi i/3)$, whose trilinearity ensures the cocycle identity. In tensor-network descriptions, this third-cohomology class is encoded in the symmetry action on a virtual boundary~\cite{WilliamsonEtAl2016,MolnarGeSchuchCirac2018SemiInjectivePEPS}. Its physical signature is the projective action of $h$ and $k$ around a $g$ flux, with factor set~\cite{Zaletel2014Detecting2DSPT,WangLevin2015GaugeInvariants}
\begin{equation}
 c_g(h,k)=\omega_p(g,h,k)\omega_p(h,k,g)/\omega_p(h,g,k).
\end{equation}
The ratio $\chi_p(g,h,k)=c_g(h,k)/c_g(k,h)$ is invariant under rephasing the defect operators. Substituting the cocycle yields $\chi_p=\zeta^{p\Delta}$ with $\Delta=\det[g\ h\ k]$, fixing the topological response independently of any bulk readout.

We realize these phases via the group-cohomology construction~\cite{ChenGuLiuWen2013GroupCohomology,Arxiv2607_12023} on a periodic square lattice of side $12L$, for a positive integer $L$. Each vertex hosts four registers storing the labels of its four adjoining plaquettes, with each plaquette named by its southwest vertex. Taking rows to increase downward and columns to the right, the northeast, northwest, southwest, and southeast registers of vertex $(i,j)$ carry plaquette indices
\begin{equation}
 a=(i,j),\ b=(i,j-1),\ c=(i+1,j-1),\ d=(i+1,j).
\end{equation}
Writing $[X]$ for the computational basis configuration in which each plaquette label $X_a$ is repeated at its four corners, and setting $n=(12L)^2$, the normalized fixed-point state is
\begin{align}
 \Ket{\Phi_p}&=27^{-n/2}\sum_X\zeta^{p F(X)}\Ket{[X]},\\
 F(X)&=\sum_{[i,j,k]}\epsilon_{ijk} z_i x_{ij}y_{jk},
 \quad x_{ij}=x_j-x_i .
 \label{eq:cup}
\end{align}
Here $i,j,k$ label plaquettes, $X_i=(z_i,x_i,y_i)$, and differences of $y,z$ follow the convention for $x$. At each vertex $\epsilon_{ijk}$ is $+1$ for $[a,d,c]$ and $-1$ for $[a,b,c]$. Symmetry translation by $u\in G$ adds $u$ to every physical register in its support, using the same representation on both input states. Because $x_{ij}y_{jk}$ is the coboundary of $x_i y_{ij}$, its sum over the closed lattice vanishes, so $\Ket{\Phi_p}$ is strictly invariant under global translations.

To relate Eq.~\eqref{eq:cup} to the standard cone convention, abbreviate $X_a$ by $a$ inside $\omega_p$; the cone vertex amplitude is
\begin{equation}
 \frac{\omega_p(d-a,-d,a)\omega_p(c-d,-c,a)}
 {\omega_p(b-a,-b,a)\omega_p(c-b,-c,a)} ,
\end{equation}
whose exponent in units of $p$ is $y_i z_{ij}x_{jk}$ summed over the same oriented triangles. On each triangle, this differs from~Eq.~\eqref{eq:cup}~by
\begin{equation}
 \delta(z_i x_{ij}y_j)_{ijk}-z_{ij}x_{jk}y_{ik},
\end{equation}
where $\delta f_{ijk}=f_{jk}-f_{ik}+f_{ij}$. The coboundary term cancels on shared edges, whereas the second term depends solely on increments and therefore defines an on-site symmetric phase that cancels in every regional overlap. All preparation circuits constructed below act on Eq.~\eqref{eq:cup} in this fixed symmetry representation.

\subsection{An overlap from one compatible assignment}
We partition the lattice into six regions whose half-open row and column intervals below are scaled by $L$:
\begin{align}
 A_1&=[4,8)\times[4,8),\nonumber\\
 B_1&=[4,10)\times[8,10),& B_2&=[4,8)\times[2,4),\nonumber\\
 C_1&=[2,4)\times[2,10),& C_2&=[8,10)\times[2,8),
\end{align}
with $A_2$ the complement. Every site belongs wholly to one region. On $r$ copies, a word $W$ acts in each region $i$ by the same rule at every corner: $Y=P_iX+b_i$, where $X,Y\in G^r$ collect the input and output labels, $P_i$ permutes the replicas, and $b_i\in G^r$ lists the shifts in output order. A plaquette contributes to the overlap only if the rules of all regions incident on it admit a common solution; if any plaquette fails to match, the overlap vanishes.

Given one compatible assignment, holding all translations fixed allows us to add any increment at plaquette $a$ that is constant on each orbit of the incident relative permutations $P_i^{-1}P_j$. Denoting the number of such orbits at plaquette $a$ by $o_a$, there are $27^{o_a}$ independent choices at $a$. Remarkably, all compatible assignments yield the same net phase exponent
\begin{equation}
 D=\sum_{\alpha=1}^r [F(X_\alpha)-F(Y_\alpha)].
\end{equation}
To verify this invariance, update one plaquette at a time and subtract its old label globally from every copy, separately on the ket and bra sides (leaving $F$ unchanged). On every triangle touching that plaquette, the old and new labels on the ket and bra sides then differ only by a permutation of replicas, so the ket and bra phase changes cancel identically. Counting the independent choices across all plaquettes gives the exact overlap
\begin{equation}
 \langle W\rangle_p=27^{-\sum_a(r-o_a)}\zeta^{pD}.
 \label{eq:exactW}
\end{equation}

Direct contraction at the fixed points separates magnitude from phase in Eq.~\eqref{eq:exactW}. For general states, which combinations of multipartite overlaps cancel nonuniversal local factors is a separate question~\cite{Sheffer2026LocallyAchiral,DelZottoGaddePutrov2026PLBordism}.

The exponent $D$ is alternating and trilinear in the three coordinate solutions. Interchanging the last two coordinates turns their sum of increment products into $-\delta(x_{ij}y_{ij})$; summing by parts against $z_i$ leaves only increment terms, whose ket and bra contributions cancel by the regional rules. Invariance under cyclic permutation of the coordinates follows from the cone identity above. Because these arguments act on each coordinate independently, the alternating trilinear form descends to the quotient by global translations; in particular, linearly dependent coordinate solutions produce $D=0$.

In the simpler two-copy case, swapping copies on one region measures its reduced-state purity---a scheme proposed for optical lattices~\cite{DaleyEtAl2012Entanglement} and realized with ultracold atoms~\cite{IslamEtAl2015Renyi}.

\subsection{Sign and magnitude for the standard operation}
Number the four replicas in order by the two-bit labels $\alpha=(u,v)=00,01,10,11$. Define the binary permutation shifts $\pi_A=0,\pi_B=2,\pi_C=1$ acting by bitwise addition $\oplus$, together with the signs $\sigma_A=(-1)^{u+v},\sigma_B=(-1)^u,\sigma_C=(-1)^v$, and write $g_A=g,g_B=h,g_C=k$. In region $i_1$, the standard operation adds $\sigma_i(\alpha)g_i$ to replica $\alpha$ before mapping it to $\alpha\oplus\pi_i$; in $i_2$, the same permutation acts without a symmetry translation. Write $U$ for the twists and $P$ for the subsequent permutation. On four copies of $\Ket{\phi}$, the reference is $s(\phi)=\langle P\rangle$, the twisted overlap is $\Omega(\phi)=\langle PU\rangle$, and their ratio is $m(\phi)=\Omega(\phi)/s(\phi)$.

At the $A_1 B_1 C_1$ junction, one compatible assignment of input labels $a_\alpha$ and output labels $b_\alpha$ is
\begin{align}
 a_\alpha&=\sigma_A g+\sigma_B h+\sigma_C k,\nonumber\\
 b_\alpha&=-\sigma_A g+\sigma_B h+\sigma_C k ,
 \label{eq:shifts}
\end{align}
since $b_{\alpha\oplus\pi_i}-a_\alpha=\sigma_i(\alpha)g_i$ modulo three. On every other plaquette, simply omit any term whose region $i_1$ does not touch that plaquette; no plaquette contacts both regions of the same letter.

To evaluate $D$ on the basis triple $(g,h,k)=(e_z,e_x,e_y)$, let $Z,X,Y$ be the indicator functions for contact with $A_1,B_1,C_1$. Only vertex $(4L,8L-1)$ contributes to the oriented sum $\sum Z_i X_{ij}Y_{jk}$, carrying indicator triples $111,101,100,110$ in $a,b,c,d$ order and yielding $-1$. Because the product of the three signs equals $+1$ for each ket and $-1$ for each bra, we obtain $D=-8=1\bmod 3$, and alternation extends this to $D=\det[g\ h\ k]$ for every triple. Finally, the twelve interfaces have total length $56L$: their $56L-12$ interior plaquettes each lose two independent replica labels, while the eight junctions each lose three, giving the reference $27^{-112L}$.

%% file: sm2.tex
\section{A symmetric circuit with an incorrect phase}\label{supp:star}
\subsection{Local degrees of freedom and depth}
We first show how to free local spins inside a region without appending auxiliary registers or altering the fixed-point overlap. On a pair of registers within one region that share the same plaquette label, apply $X_G^a F_G X_G^{-a}$ to the first register controlled on the value $a$ of the second, where $X_G^a$ translates by $a$ and $F_G$ is a discrete Fourier transform mapping zero to the uniform vector $\Ket{+}$. Conjugation by a common translation shifts the controlled block to the translated control value, so the gate is symmetric. It takes $\Ket{a,a}$ to $\Ket{+,a}$ for every $a$, releasing the first register cleanly across the full superposition of plaquette labels. The release gates act within one region and commute with $W$ when repeated on all copies. Since the released uniform vectors contribute unity, preparing any independent pure state $D$ on the released registers multiplies the expectation of \emph{every} regional word $W$:
\begin{equation}
 \langle W\rangle_{p,D}=\langle W\rangle_{\Phi_p}\langle W\rangle_D.
 \label{eq:factor}
\end{equation}

Each source carries a label in an additive group $H$ of order $Q$ on which $G$ acts by automorphisms $\rho(w)$, $w\in G$. A block of $b$ released registers decomposes into $27^{b-1}$ regular representations, as counted by the first coordinate together with all differences from it. Any permutation orbit $G/K$ embeds equivariantly into one regular copy by mapping each coset to the normalized uniform sum of its elements, with distinct orbits assigned to separate copies. For the elementary star we choose $H=\mathbb F_2^2$, with binary symbols $0,1,2,3$, let $T$ cycle $1,2,3$ in order while fixing zero, and set $\rho(w)=T^{\ell(w)}$ for a linear functional $\ell:G\to\mathbb F_3$. Two released registers suffice; choosing $\ell=-(1,1,1)$ produces the phase error in the Letter.

The preparation runs in four layers of bounded many-body gates. Layer one releases the registers. Layer two rotates the released blocks into blank target records, independent uniform sources at positions $j\ge1$, and the joint junction source at $j=0$ specified below. Because a controlled translation of $\Ket{+}$ would leave the target unchanged, the encoded zero is placed in a distinct symmetry-invariant direction; all rotations in layer two act within the trivial total-charge sector and extend to symmetric unitaries. On arm $i$ with $N_i+1$ sources, layer three conditionally adds the right neighbor $x_{j+1}$ into each record $j$, and layer four conditionally subtracts the left neighbor $x_j$ while also copying $x_{N_i}$ into the end register by controlled addition. On each basis component this yields
\begin{equation}
 \Ket{x_0,\ldots,x_{N_i}}\,
 \Ket{(x_{j+1}-x_j)_{0\le j<N_i}}\,\Ket{x_{N_i}} .
\end{equation}
This arithmetic commutes with $\rho$ and is extended by the identity outside the code space.

For every $L\ge64$, the following explicit layout embeds up to $16$ stars on the lattice. Express coordinates as offsets from $(4L,8L)$, and in lane $a=1,\ldots,16$ set $N_A=\lfloor(2L-68)/4\rfloor$ and $N_B=N_C=L-17$, populating only the lanes needed. The leftmost register of each block sits at
\begin{center}
\small
\begin{tabular}{@{}cccc@{}}
\toprule
Arm & Source $j$ & Difference $j$ & End\\
\midrule
$A$&$(a,32+4j)$&$(-a,32+4j)$&$(a,2L+4)$\\
$B$&$(-a,-36-4j)$&$(a,-36-4j)$&$(a,-4L-8)$\\
$C$&$(32+4j,-4a-4)$&$(32+4j,4a)$&$(4L+4,-4a-4)$\\
\bottomrule
\end{tabular}
\end{center}
Each block occupies $b$ consecutive northeast registers, each paired with the northwest register one site to its right; merging all releases in a block produces a single gate on $b+1$ sites. Lane pairs $2i+1,2i+2$ ($0\le i<8$) can also carry branch flags starting at $(i,-8),(i,4),(-i-1,-8)$, with two registers per flag. East and west lanes lie on distinct rows or disjoint column intervals, while south lanes begin at row $32$ with at least four columns between block starts, clear of the flags. The stride of four accommodates $b\le3$ along with its release controls, keeping all composite release gates site-disjoint. Each source enters at most one gate per writing layer, with the final copy to the end register performed in layer four while the remaining sources act as subtrahends, so no two gates within a layer share a site. Every end register lies inside its target outer region a bounded distance from its last source. The periodic Manhattan diameter of every gate is at most $192$. We use two elementary stars for the false angle, six enlarged stars for the nonzero table, and eight pairs of elementary stars for indistinguishability under all allowed regional measurements. Each pair shares one three-valued flag stored in three places. Its central gate acts on $18$ released registers: two for each of six junction labels and two per flag copy.

\subsection{Eliminating the interiors of the arms}
For arms $A,B,C$, respectively, the sources reside in $B_1,C_1,A_1$, the difference records in $C_1,A_1,B_1$, and the ends in $A_2,B_2,C_2$. Let $\psi(x^A_0,x^B_0,x^C_0)$ be the globally invariant amplitude of their joint junction state. Applying the global ket and bra translations of Eq.~\eqref{eq:shifts} inside the contraction removes the three central twists and leaves a twist $-\sigma_i g_i$ at end $i$. In binary copy notation, let $s_i,t_i$ denote the source and difference permutations, and set $q_i=s_i\oplus t_i$ and $r_i=s_i\oplus\pi_i$; in arm order,
\begin{equation}
 (s_i)=(2,1,0),\quad(q_i)=(3,1,2),\quad(r_i)=(2,3,1).
\end{equation}
Indicating replica indices in brackets, matching the difference records forces $x_j[\alpha]-x_j[\alpha\oplus q_i]$ to remain constant along arm $i$, while the end register imposes $x_{N_i}[\alpha\oplus r_i]=\rho(-\sigma_i(\alpha)g_i)x_{N_i}[\alpha]$. Because shifting $\alpha$ by $q_i$ preserves $\sigma_i$ whereas shifting by $r_i$ reverses its sign, the sole constraint surviving at the origin is
\begin{align}
 x_0[r_i]-x_0[r_i\oplus q_i]
 =\rho(-g_i)(x_0[0]-x_0[q_i]).
 \label{eq:end}
\end{align}
This condition is also sufficient: given any compatible junction labels, one may pick two free values at each interior position (one per pair) and one at the end, yielding $Q^{2N_i-1}$ completions against an amplitude weight of $Q^{-4N_i}$. Writing $A_\alpha,B_\alpha,C_\alpha$ for the three initial symbols, the star contributes the raw overlap factor
\begin{align}
 Q^{-2\sum_i N_i-3}\!
 \sum_{\rm compatible}\prod_{\alpha=0}^3
 &\psi(A_\alpha,B_\alpha,C_\alpha)\nonumber\\[-2pt]
 {}\times&\overline{\psi(A_{\alpha\oplus2},B_{\alpha\oplus1},C_\alpha)} .
 \label{eq:sum}
\end{align}
Setting all three twists to zero in the same expression gives the reference.

\subsection{The phase at one junction}
Denote by $[d]_3$ the representative in $\{0,1,2\}$ of $d\in\mathbb F_3$, and set $\xi=\exp(2\pi i/9)$. Choose the globally invariant junction state
\begin{equation}
 \frac13\sum_{a,d\in\mathbb F_3}\xi^{[d]_3}
 \Ket{T^a1,T^{a+d}1,T^{a-d}1},
 \label{eq:center}
\end{equation}
on which a simultaneous symmetry shift changes only $a$. Writing the three exponents as $a,b,c$, the support satisfies $a+b+c=0$ and $d=b-a$. Requiring all four input and four output triples to lie in this support imposes $a_{\alpha\oplus2}+b_{\alpha\oplus1}=a_\alpha+b_\alpha$. Three of these four constraints are independent, so with $c=-a-b$ the general solution takes the form
\begin{equation}
 \begin{pmatrix}
 a&a+u-w&a+u&a-w\\
 b&b-u&b+v-u&b+v\\
 c&c+w&c-v&c+w-v
 \end{pmatrix},
 \label{eq:four}
\end{equation}
where $u=a_2-a_0$, $v=b_3-b_0$, and $w=c_1-c_0$. In the first row, the two pairs differ by a common rotation $T^u$, and their bitwise difference vanishes if and only if $w=0$. Because $T$ fixes no nonzero difference, Eq.~\eqref{eq:end} enforces the first condition below, and the remaining two rows yield the others, with $e_i=-\ell(g_i)$:
\begin{align}
 &w=0\ \text{or}\ u=e_A,\quad
 u=0\ \text{or}\ v=e_B,\nonumber\\
 &v=0\ \text{or}\ w=e_C .
 \label{eq:step}
\end{align}

The four input phase indices are $d$ shifted by the even-size subset sums of $u,v,w$, whereas the output indices use the odd-size subset sums. Letting $S$ increment $d$ by one modulo three, the net exponent difference becomes the triple finite difference
\begin{equation}
 (1-S^u)(1-S^v)(1-S^w)[d]_3=3uvw\pmod 9 .
\end{equation}
This vanishes whenever any step is zero; for three unit steps it follows from $(1-S)^3=3(S^2-S)$, and negative steps follow from $1-S^{-1}=-S^{-1}(1-S)$.

Without twists, at most one step can be nonzero, leaving seven assignments per initial triple and $s(D)=4^{-2\sum N_i-3}63/3^8$. When all $e_i\ne0$, any nonzero step forces all three to be nonzero, leaving only $(0,0,0)$ and $(e_A,e_B,e_C)$. When exactly one $e_i$ vanishes, five solutions survive: for example, $e_A=0$ forces $u=0$, giving three choices at $v=0$ and one for each nonzero $v$. When at least two vanish, there are again seven solutions. The ratio $r_\ell=m(D)$ is therefore
\begin{equation}
 r_\ell=\begin{cases}
 (1+\zeta^{e_Ae_Be_C})/7&\text{no zero},\\
 5/7&\text{one zero},\\
 1&\text{otherwise}.
 \end{cases}
 \label{eq:scalar}
\end{equation}
Reversing the signs of the junction phases complex-conjugates $r_\ell$.

\subsection{A fixed state and two observation scales}
To construct a single fixed preparation on the infinite square lattice whose readout phase has no large-scale limit, center the six-region patterns at a common origin by translating $(6L,6L)$ to zero. By the placement above, all gates for a pair of stars lie inside the square shell $2L-68\le\|x\|_\infty\le4L+12$. Choosing scales $L_n=64^{n+1}$ ($n\ge0$) makes these shells pairwise disjoint, so placing one star pair in every shell defines a single depth-four circuit on local observables. At scale $L_n$, every earlier shell lies wholly inside $A_1$ and every later shell lies wholly in $A_2$, where the standard operation is the identity. At scale $8L_n$, the $n$th shell also falls inside $A_1$ while the next shell begins beyond $48L_n$. Because symmetric gates supported wholly within a single region commute with the probe, they leave the overlap unchanged. Moreover, the residual fixed-point overlap agrees with that on a sufficiently large torus because its defining plaquettes and site phases are local. This establishes both subsequences for one spatially nonuniform state.

%% file: sm3.tex
\section{Two distinct obstructions to identification}\label{supp:blind}
\subsection{Equal nonzero tables from different preparations}
Because the elementary star projects all three group elements along a single functional $\ell$, its phase is symmetric under permuting $(g,h,k)$ rather than alternating. We realize one signed term of the determinant by assigning distinct projections to the arms while preserving simultaneous symmetry.

To achieve this, enlarge the additive alphabet to $H=(\mathbb F_2^2)^6$, of order $Q=4096$. Let $f_1,\ldots,f_6$ denote the three single-coordinate projections and the three pairwise sums, and define
\begin{equation}
 \rho(x)=\bigoplus_{j=1}^6 T^{f_j(x)},\quad
 \iota(x)=\rho(x)(1,1,1,1,1,1).
\end{equation}
For any $d\ne0$, the difference $\iota(x+d)-\iota(x)$ has trivial stabilizer under $\rho$: given any nonzero translation $y$, either $d$ and $y$ share a coordinate in their supports, or else their supports are disjoint and the sum of one coordinate from each support is nonzero on both; in either case, that component of the difference is altered by $\rho(y)$. Furthermore, every nonzero $y$ acts nontrivially on at least three of the six components and thus fixes at most $4^3$ symbols. Orbit counting bounds the number of orbits by $(4096+26\cdot64)/27$, so three released registers suffice to embed $H$.

Now let $J(x_1,x_2,x_3)=(x_2,x_3,x_1)$, let $l$ project onto the first coordinate, and choose invertible matrices $A$, $B=JA$, and $C=-(I+J)A$ (invertible since the sole eigenvalue of $J$ over $\mathbb F_3$ is one). For $a,b\in G$ and $c=-a-b$, prepare the junction state as the superposition of
\begin{equation}
 \Ket{\iota(A^{-1}a),\iota(B^{-1}b),\iota(C^{-1}c)}
\end{equation}
with amplitudes $\xi^{[l(b-Ja)]_3}/27$. A common symmetry translation adds $Ax,Bx,Cx$ to $a,b,c$, preserving both the support and the amplitudes. Only the junction labels are restricted to these orbits; all noncentral sources, including the last on each arm, remain uniform over $H$.

Equation~\eqref{eq:four} now holds componentwise for the group vectors. By the trivial-stabilizer property, the three nonzero-step conditions in Eq.~\eqref{eq:step} become $u=-Ag$, $v=-Bh$, and $w=-Ck$, producing phase-index steps $-l(I+J)u$, $lv$, and $lJw$. For a signed permutation matrix $R$, set
\begin{equation}
 A=MR,\qquad M=\begin{pmatrix}
 1&1&0\\0&-1&0\\0&1&1
 \end{pmatrix}.
\end{equation}
Because the rows of $M$ are $l(I+J)$, $-lJ$, and $lJ(I+J)$ and $M^2=I$, whenever all three twists are nonzero the active branch acquires phase $\zeta^q$ with $q=(Rg)_1(Rh)_2(Rk)_3$, while the zero-step branch contributes unity. When exactly one twist vector vanishes, $27+26=53$ solutions survive (one free vector when the next step is zero, and one completion per nonzero next step); when at least two vanish, $1+3\cdot26=79$ solutions survive. All solutions in these degenerate cases carry unit phase.

By Eq.~\eqref{eq:sum}, each star has reference $Q^{-2\sum_iN_i-3}79/27^6$ and ratio $(1+\zeta^q)/79$, $53/79$, or $1$ in the three cases above. None of these values is zero. Including all six permutation matrices $R$ with their permutation signs inserted into the first row yields $\sum_R q=\Delta$. Because each ratio divided by its complex conjugate equals $\zeta^q$, their product $F$ satisfies $F/\bar F=\zeta^\Delta$. Decorating $\Ket{\Phi_+}$ with these six stars and $\Ket{\Phi_-}$ with the six stars having complex-conjugated junction amplitudes produces identical references and, since $\zeta^\Delta F=\zeta^{-\Delta}\bar F$, identical raw complex overlaps for every triple $(g,h,k)$.

\subsection{Completing the permutation argument}
\paragraph*{Dimension bound.}
We bound the number of independent shifts by exploiting the fact that each region has the same shift vector at all four of its junctions. Working over $\mathbb F_3$, associate to each region its input-to-output permutation matrix $P_i$. At any junction where regions meet, the input and output plaquette labels must satisfy, in every group coordinate,
\begin{equation}
 Y=P_iX+b_i
 \label{eq:match}
\end{equation}
for all incident regions $i$, where $X,Y,b_i$ are $r$-component vectors for $r$ replicas. Viewing the eight junctions as the vertices of a cube and the six regions as its faces [\spatialcube{}], let $q$ denote the dimension of the space of compatible translation tuples $(b_i)$ modulo the trivial shifts $b_i=t-P_i s'$ generated by common vectors $s',t$ (independent global translations on each ket and bra). Because the phase exponent is an alternating trilinear form on three elements of this quotient (Sec.~S1), distinguishing the two fixed points requires $q\ge3$.

To bound $q$, assign to each edge $e$ separating faces $i$ and $j$ the distance $d_e$, equal to $r$ minus the number of cycles of $P_i^{-1}P_j$ (including fixed points), and to each vertex $v$ the quantity $h_v$, defined as $r$ minus the number of orbits of the three incident relative permutations. Select a starting vertex and shift one compatible solution there to $X=Y=0$, setting the three incident translations to zero. Moving along the edge shared by faces $j$ and $k$ to the adjacent vertex $w$, where the newly incident face is $i'$, restricts the translation on $i'$ to the subspace
\begin{equation}
 (P_j-P_{i'})\operatorname{Fix}(P_j^{-1}P_k).
\end{equation}
By rank-nullity, this image has dimension $h_w-d_e$. Summing the resulting three edge bounds over all eight starting vertices yields
\begin{equation}
 8q\le3\sum_v h_v-2\sum_e d_e
 \le\sum_v h_v\le8(r-1).
\end{equation}
The middle inequality holds because the three relative permutations around any vertex $v$ multiply to the identity. Factoring each into a minimal product of transpositions requires at least $h_v$ transpositions that merge distinct cycles to build the orbits, and at least as many transpositions that split cycles back apart to return to the identity; the three incident edge distances therefore sum to at least $2h_v$.

For a distinguishing word on four copies, $q\ge3$ forces equality throughout this chain. In particular, the three candidate images at any starting corner vary independently, so each coincides with the full space of compatible translations supported on its new face alone. Its dimension $k_i=3-d_e$ is therefore independent of the starting corner and constant across all four parallel edges in that direction, with the three directional dimensions summing to three.

\paragraph*{Nonzero phase.}
To determine which saturated permutation assignments can produce a nonzero phase, we reduce the lattice sum to the surface of the spatial cube. On any face, compatible copy arrays $(X,Y)$ lie in the affine graph of that region's rule. The difference of the two triangle sums in Eq.~\eqref{eq:cup} defines a closed two-cochain on that graph: its coboundary is the difference of the sums of $dz\,dx\,dy$, which vanishes because the increments are merely permuted between ket and bra. Any interface path can therefore be replaced by the straight edge connecting its endpoint assignments: coning both paths to a common point of the two adjacent affine graphs produces fillings that enter the two neighboring faces with opposite signs and cancel. Inside any single affine graph, a closed two-chain likewise bounds its cone, removing any residual cycle from the exterior region. Triangulating the six square faces thus yields the exact same evaluation as the original lattice.

Suppose a directional dimension $k_i=3-d_e$ vanishes. The four edges parallel to that axis then carry relative four-cycles. On an edge carrying a relative four-cycle, the difference between the two endpoint input vectors is constant across copies, and the output difference equals the same constant. If all four parallel edges along one axis have this property, subtract the corresponding edge's increment from all ket and bra entries at each vertex on one end face. Simultaneously shifting all ket and bra entries at a vertex by the same scalar leaves the phase unchanged, because on every incident face the ket and bra changes cancel after subtracting the old value globally, as in Sec.~S1. The two end faces then coincide with opposite orientations while the side faces become degenerate along that axis, forcing the net evaluation to vanish. Every edge must therefore satisfy $d_e=2$.

On four elements, $d_e=2$ leaves only two conjugacy classes: a three-cycle or a product of two disjoint transpositions. To eliminate three-cycles, normalize the three matrices at a chosen corner to $I,S,T$, and denote by $w,u,v$ the corner input vectors of compatible translations supported individually on those three faces; they are fixed by $S^{-1}T,T,S$, respectively. Up to overall orientation, the phase exponent evaluated on this basis is
\begin{equation}
 \langle(I-S)w,u\odot v\rangle ,
 \label{eq:corner}
\end{equation}
where $\odot$ denotes entrywise multiplication.

To derive Eq.~\eqref{eq:corner}, label the chosen corner $111$ and its three incident regions $A^1,B^1,C^1$, and set the three translations incident at the opposite corner $000$ to zero. Saturation of the dimension bound yields a basis of three solutions whose translations are supported on the single faces $A^1,B^1,C^1$ separately; use these as the $z,x,y$ coordinates. On the face opposite its support, each solution can be set to zero at every vertex because all incident translations vanish there and the relative group has a single orbit. After relabeling, denote the permutations at $111$ by $I,S,T$ in face order (with $T$ here a copy permutation, so $S^{-1}T$ acts on the four copy slots). Because each solution is untranslated on two of the three faces at $111$, the three corner input vectors $w,u,v$ are fixed by $S^{-1}T,T,S$, respectively. Only face $A^1$ contributes to the $z$ term: there the output $z$ differs from the input by $(S-I)w$, while $x$ and $y$ are unchanged. Triangulating $A^1$ as $[00,10,11]-[00,01,11]$, the second triangle has zero first $x$ increment. On the first triangle, the $x$ value at $10$ differs from $u$ by a vector fixed by $S$ (along the shared $A^1,B^1$ edge); its product with $v$ remains fixed by $S$ and is therefore orthogonal to $(I-S)w$. This establishes the stated pairing up to overall orientation, and relabeling corners or permuting axes changes at most the sign.

If $S^{-1}T$ is a three-cycle fixing slot $a$, then $w$ is proportional to the unit vector at $a$ modulo constant vectors. Since $Sa=Ta$, the entrywise product $u\odot v$ takes equal values at slots $a$ and $Sa$, causing the inner product to vanish. Every relative permutation across an edge must therefore be a double transposition.

Fixing one face to the identity consequently places all six permutations inside the Klein four-group, whose three nonidentity elements each fix a distinct nonconstant character line. These are the sign patterns $(+,-,-,+)$, $(+,+,-,-)$, and $(+,-,+,-)$ up to scale. Pulling back the line of translations supported on the first face by its permutation yields the nonconstant line fixed by $S^{-1}T$. Because this line cannot depend on which endpoints of the other two axes are chosen, varying one endpoint at a time forces opposite faces to carry identical permutations. This leaves three choices for $B$ and two for $C$.

\paragraph*{Reduction to standard twists.}
For the standard permutations, expand each region's input-side shifts in the Klein four-group character basis $1,\sigma_A,\sigma_B,\sigma_C$. The change of basis is invertible over $\mathbb F_3$. In each character mode, two incident faces sharing the same permutation eigenvalue must carry the same shift coefficient. This condition is also sufficient: each nonconstant mode has both eigenvalues $+1,-1$ at a junction, giving two independent equations for the mode coefficients of $X$ and $Y$. The constant mode has only $+1$, leaving one solvable equation. Since each two-letter contact graph is complete bipartite, the constant mode is common to all six regions, whereas in mode $\sigma_i$ the four regions of the other two letters share one coefficient while $i_1$ and $i_2$ remain free. Out of these $1+3\cdot3=10$ parameters per group coordinate, global input and output translations remove one constant parameter and two per nonconstant mode, leaving precisely the three standard twists. This equivalence relies on strict global invariance of the pure state on every replica.

\subsection{A common circuit for all effects}
Returning to the elementary alphabet and the ratio $r_\ell$ of Eq.~\eqref{eq:scalar}, we now construct a single circuit that makes the expectation of every distinguishing word vanish. Pair two stars and condition the signs of their junction phases on a shared three-valued flag with branches $(+,+)$, $(+,-)$, and $(-,-)$. Superpose the three branches with equal amplitude $1/\sqrt3$, recording the flag in orthogonal symmetry-invariant states in each of the three central regions (two released registers per flag provide enough trivial representations). Matching the flags under the regional permutations forces the branch label at $\alpha$ to agree with those at $\alpha\oplus1$ and $\alpha\oplus2$, locking all four inputs and outputs to the same branch. Each branch contributes $1/81$ before normalization, while the combined reference is $1/27$ times the product of the two single-star references, yielding the ratio multiplier
\begin{equation}
 (r_\ell^2+|r_\ell|^2+\bar r_\ell^2)/3 ,
\end{equation}
which vanishes whenever all three projections under $\ell$ are nonzero.

Applying this module to the eight functionals $(1,a,b)$ with $(a,b)\ne(0,0)$ eliminates all independent triples. In the dual basis of any independent triple, the projective points nonzero on all three columns are $[1:\pm1:\pm1]$, no three of which are collinear. Because the omitted projective points consist of a line together with one additional point, they can cover at most three of these four points. Thus at least one module cancels the overlap for each independent triple. By the preceding reduction, this accounts for every word distinguishing the fixed points. Since Eq.~\eqref{eq:factor} preserves equality on all remaining words, the two prepared states give identical expectations across the entire measurement algebra. Unlike the nonzero-table construction, which uses two different circuits, this common circuit relies on zeros.

Finally, reversing the first subtraction on each of the 48 arms decouples the junctions (together with their flags) from the remaining chains. Every resulting component is globally invariant and touches at most one region of each letter. Applying Eq.~\eqref{eq:shifts} with the absent twists set to zero removes all twists on each component independently. Because each component has a strictly positive reference (Sec.~S4), the original phase ratios return without requiring the reference magnitude itself to be restored.

\paragraph*{Sensitivity to the branch weights.}
Leave all 48 arms intact and change only the central gate of the $\ell=(1,1,0)$ module. Give its three branches, in the order above, amplitudes $\sqrt a,\sqrt b,\sqrt a$, where $a=(1-\lambda)/3$, $b=(1+2\lambda)/3$ and $-1/2\le\lambda\le1$. The joint junction states including their flags are orthogonal symmetry singlets, so the same symmetric rotation implements this change on both inputs.

\begingroup\displaywidowpenalty=10000
For a regional effect $E$ ($0\le E\le I$ in the complex span of four-copy words), let $\delta_\lambda(E)$ be its four-copy probability for $p=+1$ minus that for $p=-1$. Words with equal bare expectations still agree by Eq.~\eqref{eq:factor}. For every other word, the flags match across four kets and four bras. Each branch probability thus enters to the fourth power. If $X,Y,Z$ are the probability differences for $E$ with just the respective branch retained in this module, linearity in the words gives $\delta_\lambda(E)=a^4(X+Z)+b^4Y$. Equal weights give $X+Y+Z=0$, and $\lambda=1$ selects $Y$. Hence the largest absolute probability~difference~satisfies
\[
 D_L(\lambda):=\sup_E|\delta_\lambda(E)|=|b^4-a^4|D_L(1).
\]\par\endgroup

Take $g=(1,0,1)$, $h=(1,1,0)$ and $k=(1,0,-1)$, so $\Delta=1$. The eight functionals $(1,u,v)$ project these columns to $(1+v,1+u,1-v)$. Only $\ell$ gives three nonzero entries; five functionals give one zero and two give two. At $\lambda=1$ the selected branch contributes $|r_\ell|^2=1/49$. By Eq.~\eqref{eq:scalar} the raw overlap is $s_1\zeta^p(5/7)^{10}/49$, with common positive reference $s_1$. Its imaginary part changes sign, so the effect $(I+\operatorname{Im}(PU))/2$ of Sec.~S5.1 distinguishes the inputs. Here $\operatorname{Im}V=(V-V^\dagger)/(2i)$.

Any nonzero imbalance along this path therefore lifts the cancellation, with $D_L(\lambda)\sim(4/27)|\lambda|D_L(1)$ near zero at fixed $L$. At $\lambda=1$, each distinguishing word reduces to a standard twist (Sec.~S3.2). Its expectation has modulus at most $s_1$ on either input by Eq.~\eqref{eq:scalar}. By Eq.~\eqref{eq:factor}, $s_1\le 27^{-112L}$. The regular trace bounds each effect coefficient by one (Sec.~S5.2). Summing over the fixed number of words thus gives $D_L(1)\le C 27^{-112L}$ with $C$ independent of $L$.

%% file: sm4.tex
\section{Uniform recovery without knowing the preparation}\label{supp:restore}
\subsection{What a gap must separate}
We consider an unknown preparation $V$ of depth at most $D_0$ and gate diameters at most $R_0$ in the periodic Manhattan metric, with disjoint gate supports within each layer and arbitrary position dependence, subject only to the requirement that every gate commutes with common translations on its support. The circuit $V$ is fixed before the independent random controls are drawn and may differ between the two hypotheses. A test for two-dimensional $\mathbb Z_2$ SPT order can read boundary data from known projected entangled-pair tensors~\cite{ChaduteauChenHasikNeupert2026AgnosticSPT}. Here we have copies of the state but no tensor description.

Let $s$ and $\Omega$ denote the expectations of the standard permutation alone and preceded by the twists of Sec.~\ref{supp:states}, respectively. We first establish what a clean separation of junctions achieves. We move all intraregion gates outside the backward light cones of the interface-crossing gates to the output, preserving their relative order. There they cancel between bra and ket. This pruning uses the strict causal cone of a bounded-depth, bounded-range circuit, whereas a Lieb--Robinson bound for Hamiltonian evolution permits tails outside the cone~\cite{BravyiHastingsVerstraete2006LR}.

Suppose the remaining gates---those crossing an interface together with all predecessors in their backward light cones---separate into clusters such that, for each cluster, all sites within two lattice steps (in the maximum norm around physical sites, not in the abstract cube of regions) jointly meet only regions incident at a single junction, or a subset of those regions, and these enlarged neighborhoods are mutually disjoint between clusters.

We prove that under this separation the twisted overlap equals $\chi_p$ times the untwisted overlap. Fix one compatible pair of arrays of input and output labels as in Sec.~\ref{supp:states}. Near each cluster, assign the common solution for its junction to every plaquette touching the cluster and to every plaquette sharing a vertex with those; the two-step neighborhood condition ensures that these choices are mutually consistent. Complete the arrays elsewhere one plaquette at a time, and subtract them from the ket and bra labels of the actual contraction. Outside the clusters, this turns the regional constraints into pure permutations. Inside each cluster, the subtractions act as uniform translations per copy---independently on the ket and bra sides---which pass through the symmetric gates and cancel the twists imposed at measurement.

It remains to compare the phases contributed by the fixed-point wavefunctions. Starting from the chosen arrays, we turn on the residual variables one plaquette at a time and compare each increment with the same change starting from zero. On any plaquette not touching a cluster, all incident sites satisfy either the original or the untwisted matching rules; subtracting the old plaquette values globally on each side reduces both phase increments to differences of permuted triangle terms, hence to zero. On a plaquette touching a cluster, the two compared configurations differ by constants across all incident triangles; extending those constants to global shifts leaves the closed-lattice phase increment unchanged, without assuming that gates inside a cluster preserve basis labels. The net phase difference is therefore set entirely by the chosen arrays, giving
\begin{equation}
 \Omega=\zeta^{p\Delta}s.
 \label{eq:exactgap}
\end{equation}

The reference sets the scale for local errors. It is strictly positive and bounds the magnitude of a contraction with one independent unitary on each replica edge. To see this, group the six regions by letter into three parties $A,B,C$. For any pure state $\Ket{\phi}$, expanding $\Tr_A\Ket{\phi}\Bra{\phi}$ in orthonormal Hermitian operator bases on $B$ and $C$ yields a real coefficient matrix $M$. Because the two replica pairings identify the two sets of operator indices along orthogonal directions of the contraction, the reference takes the form
\begin{equation}
 s_\phi=\Tr[(MM^{\mathsf T})^2]>0
\end{equation}
for every nonzero state.

To bound contractions with arbitrary edge unitaries, we switch from the spatial cube of \spatialcube{} to a replica cube whose vertices hold the four kets and four bras. Indexing the copies by bit pairs $(u,v)=00,01,10,11$ in order, place ket $(u,v)$ at $(u\oplus v,u,v)$ and bra $(u,v)$ at $(1\oplus u\oplus v,u,v)$. Each edge contracts one of the three parties $A,B,C$ and may carry an independent unitary. We adapt the reflecting-cut argument of Gadde and Jain~\cite{GaddeJain2025CoxeterMonotones} to allow these edge unitaries. Cut perpendicular to one axis and apply Cauchy--Schwarz. The magnitude is bounded by the geometric mean of two contractions, each pairing one half with its reflected complex conjugate. Unitaries on the cut cancel against their adjoints, while unitaries on the other edges remain. Repeating the reflection along the two remaining axes removes all insertions and leaves untwisted reference cubes. The bound is therefore $s_\phi$; in particular, $|\Omega|\le s$.

\subsection{Uniform lists of possible gate locations}
Because only the bounds $D_0$ and $R_0$ are known, we cover every possible gate location with a fixed grid of blocks. Along each axis, partition the torus into intervals of length $4R_0+2$, absorbing any remainder into the last interval, and form a second partition shifted by $2R_0+1$. An arc of radius $R_0$ cannot cross both sets of cuts, so the four Cartesian products of the two coordinate partitions cover every gate. Assign each gate to a containing block and pad unused blocks with identities. Since gates within an original layer commute, we may fix the order of its four tilings in advance, writing $V_{ta}$ for the product assigned to block $a$ of refined layer $t$, $V_t=\prod_a V_{ta}$, and $V=V_m\cdots V_1$ with $m=4D_0$.

For each selected block we sample $R_{ta}$ independently and uniformly from a finite $\eta$-net of allowed single layers of disjoint symmetric gates in that block, storing one implementation per net point. Elsewhere $R_{ta}=I$. Each support pattern gives a compact set. Their finite union contains every possible $V_{ta}^\dagger$, so we need no universality for general charge-conserving unitaries~\cite{Marvian2024AbelianCircuits}.

Write $R_t=\prod_a R_{ta}$ and apply the control $R=R_1\cdots R_m$ in reverse physical order. Inserting the prefixes $P_{t-1}=V_{t-1}\cdots V_1$ (with $P_0=I$) and their inverses gives
\begin{equation}
 RV=\prod_{t=1}^m\prod_a P_{t-1}^{\dagger}(R_{ta}V_{ta})P_{t-1}
 \label{eq:reverse}
\end{equation}
with $t$ increasing to the right. In particular, no other control enters a given effective gate, and blocks within the same layer still commute after conjugation by their common prefix. A ball of radius $m$ times the maximum block diameter centered at a site in each block encloses the enlarged support. For each $t$ separately, we color the intersection graph of these balls and schedule one color at a time, preserving the layer order in Eq.~\eqref{eq:reverse}. Both the overlap degree and $m=4D_0$ are bounded, so the effective depth $D'$ and range $R'$ are bounded. This regrouping adds no physical gates.

We prune the circuit using these nominal supports. The backward light cone of any crossing gate lies within distance $(D'+1)R'$ of an interface. Setting $b=(D'+2)(R'+2)+10$, we place a box of half-width $20b$ on the interior of each of the twelve interfaces, more than $50b$ from all junctions and bends, and select all slots whose enclosing balls meet these boxes (increasing $R'$ if needed to dominate the ball diameters). Each group consists of one such box on every interface, with distinct boxes separated by more than $50b$. Any fixed number $K$ of groups fits for all sufficiently large $L$, and each group contains at most $M_0$ slots for a constant independent of $K$ and $L$. When all slots of one group implement exact inverses, empty cross sections open across the strips of half-width $2b$. Transitively merging remaining supports at distance at most five produces clusters with disjoint two-step neighborhoods; the gaps prevent any cluster from reaching a second junction, while parallel nonincident segments remain macroscopically separated. Equation~\eqref{eq:exactgap} therefore holds regardless of the control choices in all other groups.

\subsection{Controlling a ratio of averages}
If the largest net contains $N$ points, any given group approximates all its required inverses within $\eta$ with probability at least $\delta=N^{-M_0}$. Let $d$ bound the single-copy Hilbert-space dimension of the union of one group's output cones, which is finite since both the slot count and cone size are bounded. Replacing the controls in one group multiplies the output state by a unitary $W$ supported on this union. To compare the resulting overlaps, we adapt the product-operator expansion used to bound entanglement growth~\cite{KimEtAl2026SpectralSIE}. For $O=P$ or $PU$, define
\begin{equation}
 B=(W^\dagger)^{\otimes4}O W^{\otimes4}O^\dagger .
\end{equation}
Because $O$ acts sitewise across replicas, $B$ acts on those same sites in all four copies. Expanding $B$ in tensor products of local Weyl operators orthonormal for the normalized trace, the Cauchy--Schwarz inequality bounds the sum of the absolute coefficients by $d^4\|B\|$. Every Weyl string multiplying $O$ contributes only unitary edge insertions to the cube, so comparing the two references in both directions yields
\begin{equation}
 d^{-4}\le s'/s\le d^4 .
 \label{eq:compare}
\end{equation}
If the group contains at most $M_0$ slots and each sampled control lies within $\eta$ of its ideal inverse, replacing the group by those exact inverses costs $\|W-I\|\le M_0\eta$. Expanding $B-I$ instead, whose operator norm is at most $8M_0\eta$, shows that each overlap changes by at most $8d^4M_0\eta s$, where $s$ is the actual reference. Since the comparison point has exact inverses across the entire group, combining the numerator and denominator bounds gives the relative error estimate with $C=16d^4M_0$.

The ratio $\mathbb E\Omega_R/\mathbb E s_R$ is the mean of $m_R=\Omega_R/s_R$ under the tilted law with weight $s_R/\mathbb E s_R$. Fix all groups but one. Before weighting, its success probability is at least $\delta$. By Eq.~\eqref{eq:compare}, the largest reference weight is at most $d^4$ times the smallest, leaving a conditional success probability of at least $\delta d^{-4}$. Applying this bound successively gives a probability at most $(1-\delta d^{-4})^K$ that all groups miss, without assuming independence under the tilted law. On that event $|\Omega_R|\le s_R$ and $|\chi_p|=1$ give $|m_R-\chi_p|\le2$. Combining this with the successful-group estimate yields
\begin{align}
 \left|\frac{\mathbb E\Omega_R}{\mathbb E s_R}-\chi_p\right|
 \le 16M_0d^4\eta+2(1-\delta d^{-4})^K .
 \label{eq:bound}
\end{align}
The geometry fixes $M_0$ and $d$. We choose $\eta$ to bound the first term, which fixes the net and $\delta$, then choose $K$ to bound the second. Neither choice scales with $L$. Under the original sampling law, $|m_R-\chi_p|>16M_0d^4\eta$ for $m_R=\Omega_R/s_R$ requires all groups to miss and thus has probability at most $(1-\delta)^K$. Rare failures could nevertheless carry large reference weights. Equation~\eqref{eq:bound} accounts for those weights and, for $\Delta=1$ and sufficiently small error, fixes the sign of $\operatorname{Im}\mathbb E\Omega_R$.

%% file: sm5.tex
\section{Exponential cost at fixed reliability}\label{supp:cost}
\subsection{An experiment achieving a positive uniform advantage}
The ratio bound in Eq.~\eqref{eq:bound} gives a binary discrimination protocol without estimating either expectation separately. Each batch uses four fresh copies prepared identically, onto which we apply the same sampled control across all four replicas. We report $\pm1$ for the two effects $E_\pm=(I\pm\operatorname{Im}(PU))/2$ in the regional algebra, where $\operatorname{Im}O=(O-O^\dagger)/(2i)$. After the controls, the readout itself needs only classical communication between regions. Write $PU=\bigotimes_i W_i$ and measure each $W_i$ spectrally on the four copies of region $i$. Its spectral projectors are polynomials in $W_i$. Denote the regional factors of $P$ and $U$ by $\widehat P_i$ and $U_i$, so $W_i=\widehat P_i U_i$. Region $A_2$ need not be measured since $W_{A_2}=I$. In $A_1$, $W_{A_1}^3=I$ because $G$ has exponent three. In $B_1$ and $C_1$, the involution $\widehat P_i$ exchanges opposite twists. Thus $\widehat P_i U_i\widehat P_i=U_i^{-1}$ and $W_i^2=I$. In $B_2$ and $C_2$, $W_i=\widehat P_i$ already squares to the identity. Each of these four regions therefore obtains a single sign and sends one bit to $A_1$, so four bits per batch suffice for this readout. At $A_1$ we multiply the local eigenvalue by the four signs to obtain $z$ and output $\pm1$ with probability $(1\pm\operatorname{Im}z)/2$. Summing the joint spectral projectors weighted by these probabilities yields $E_\pm$ with no assumption that the regional outcomes are independent. Fixing $\Delta=1$ and choosing the control parameters so that the right-hand side of Eq.~\eqref{eq:bound} is less than $\sqrt3/4$, we obtain
\begin{equation}
 p\,\operatorname{Im}\mathbb E\Omega_R\ge
 \tfrac{\sqrt3}{4}\mathbb E s_R .
\end{equation}
The single-batch probability of a correct decision is one half plus half the left-hand side.

To lower-bound $\mathbb E s_R$, note that gates acting wholly inside one region leave the reference unchanged, while each crossing gate has bounded support and can alter the reference by at most a constant factor in either direction by the same Weyl expansion. Because the crossing gates in each layer have disjoint supports confined to a bounded-width neighborhood of the interfaces, the preparation contains at most $O(L)$ crossing gates, alongside a bounded number of control gates. Starting from the fixed-point value $27^{-112L}$ therefore gives $\mathbb E s_R\ge\exp[-O(L)]$ uniformly. Since the controls are freshly and independently sampled on every batch, Hoeffding's inequality for independent binary outcomes~\cite{DRXHOEFF1963} limits the error probability after $T$ batches to at most $\exp[-2T( \sqrt3\,\mathbb E s_R/8)^2]$.

Here we apply random interface gates before a fixed binary test and retain only the measured sign. Randomized protocols for the many-body Chern number~\cite{CianEtAl2021RandomizedChernNumber} or nonlinear functionals~\cite{HuangKuengPreskill2020ClassicalShadows,DuEtAl2026OptimalRandomizedMeasurements} instead use correlations among records of separate measurements.

\subsection{A bound that includes rare outcomes}
A matching exponential lower bound already holds for the two unperturbed fixed points, even when rare outcomes and classical adaptation are permitted. Allow a common symmetric preprocessing unitary on each of the four copies, supported on any $b_L=o(L)$ sites per copy and chosen even from the preceding classical history, and condition on this choice. Unitaries on these sites can disturb the constraints on at most $4b_L$ plaquettes.

For any word whose regional permutations are not all identical, separate all regions carrying one chosen permutation from their complement. For the pairs $AB,AC,BC$, the four contact lengths in units of $L$---ordered $11,12,21,22$ by region subscripts---are
\begin{equation}
 (4,4,8,4),\quad (4,4,12,8),\quad (2,2,2,2).
\end{equation}
The cut isolating $B_2$ has length $12L$. No nontrivial cut is shorter: a single isolated region has weighted degree at least $12$, while a smaller side of size $k=2$ or $3$ has at least $4k-k(k-1)\ge6$ outgoing edges, each of weight at least two. Removing the endpoints of open segments and all touched plaquettes leaves at least $12L-12-4b_L$ independent two-region constraints.

In the computational basis, each untouched plaquette carries independent uniform input labels across the copies. A nontrivial relative permutation costs at least one free label even when symmetry shifts are allowed. Projecting the ket onto label configurations consistent with the word and the bra onto those consistent with its inverse---all other matrix elements vanish---gives each projected vector squared norm at most
\begin{equation}
 \epsilon_L=27^{-12L+12+4b_L},
\end{equation}
so the Cauchy--Schwarz inequality yields the same bound on the magnitude of the expectation. Words with equal permutations across all regions but differing shifts vanish because an untouched plaquette lies on an inconsistent edge. Only the subgroup $J$ of synchronized permutations and copywise global translations remains, and its expectation is one by symmetry.

To extend this word-by-word suppression to arbitrary effects in the regional algebra, let $\mathcal W$ denote the finite group of regional words, whose order is independent of $L$. The physical action contains the regular representation of $\mathcal W$: choosing four basis strings from distinct translation orbits in each region produces a free ordered orbit of orthogonal vectors, so positivity of a physical effect implies positivity in the group algebra. Writing $\tau$ for the coefficient of the identity (the normalized regular trace), define
\begin{equation}
 e=|J|^{-1}\sum_{j\in J}j,\quad B=eEe,\quad q(E)=|J|\tau(B).
\end{equation}
Because the states are invariant under $J$, $E$ and $B$ yield identical probabilities, and $q(I)=1$ ensures that $q$ defines a reference probability measure on the outcomes of any measurement. By positivity of $B$, every word coefficient satisfies $|\tau(w^\dagger B)|\le\tau(B)$, while all coefficients on $J$ equal $\tau(B)$. Summing the remaining words gives, for both signs,
\begin{align}
 |P_p(E)-q(E)|&\le\lambda_L q(E),\nonumber\\
 \lambda_L&=([\mathcal W:J]-1)\epsilon_L .
\end{align}
This multiplicative bound holds for events as well as individual outcomes, including continuous outcome spaces.

Whenever $\lambda_L<1$, the relative entropy between the two conditional outcome laws is bounded by their chi-squared divergence, which is at most $4\lambda_L^2/(1-\lambda_L)$. Because controls chosen from the same history have the same conditional law under either hypothesis, the chain rule~\cite{LattimoreSzepesvari2020Bandit} bounds the total relative entropy across $T$ classically adaptive batches by at most $T$ times this single-batch quantity. By Pinsker's inequality, achieving worst-case error at most a fixed $\varepsilon<1/2$ on both inputs requires
\begin{equation}
 T\ge c_\varepsilon\,27^{24L-24-8b_L}
\end{equation}
for all sufficiently large $L$, where $c_\varepsilon>0$ is independent of $L$. The upper and lower bounds agree in exponential order, though not in the exact exponent; both restrict post-control measurements to the same six-region algebra and exclude quantum memory between batches.

%% file: sm6.tex
\section{Finite checks on a specified family of gates}\label{supp:finite}
\subsection{Sensitivity to the source distribution}
We first test how the spurious phase shift responds to two deformations of the elementary star preparation: varying the junction angles and biasing the interior arm sources. Changing the two nontrivial junction phases to $\theta$ and $2\theta$ leaves the nine zero-step terms in Eq.~\eqref{eq:sum} unchanged, while of the nine active terms, six acquire angle $3\theta$ and three acquire angle $-6\theta$. The ratio becomes
\begin{equation}
 r(\theta)=(3+2e^{3i\theta}+e^{-6i\theta})/21 .
\end{equation}
Near $\theta=2\pi/9$, the error in the inferred sign persists over an interval independent of system size.

Biasing the arm sources has a qualitatively different effect. At interior source $j$ on arm $i$, set the probability of zero to $(1+3t_{ij})/4$ and each nonzero probability to $(1-t_{ij})/4$, taking positive square roots as amplitudes with $-1/3<t_{ij}<1$. A replica pair at zero offset contributes the sum of squared probabilities $(1+3t_{ij}^2)/4$, whereas a nonzero offset contributes the autocorrelation $(1-t_{ij}^2)/4$. Because each arm contains two pairs, the relative weight of nonzero offsets is captured by
\begin{equation}
 P_i=\prod_j\left(\frac{1-t_{ij}^2}{1+3t_{ij}^2}\right)^2,\qquad
 P_*=\prod_i P_i .
\end{equation}
The active twisted term involves nonzero offsets on all three arms simultaneously, whereas each nonconstant reference assignment involves just one arm. At the original junction angles, the ratio becomes
\begin{equation}
 r=\frac{1+\zeta P_*}{1+2(P_A+P_B+P_C)} .
\end{equation}
For two identical factors on $p=+1$, $\operatorname{Im}(\zeta r^2)$ carries the sign of $1-2P_*$. A fixed small nonzero bias on a positive density of sites therefore eventually removes the sign error, and for $n$ biased sites per factor with $t=c/\sqrt n$ the product converges to $P_*\to\exp(-8c^2)$. These exact thresholds are specific to this family of preparations.

\subsection{A solvable random control}
To illustrate random-control recovery in a setting where every term can be counted explicitly, we identify the four labels with the additive group of $\mathbb F_4$ so that $T$ multiplies by a primitive element. Replace each recorded difference by $y-ax$ for a fixed unknown nonzero $a$ at that position, and add $bx$ with $b$ drawn uniformly from $\mathbb F_4$, independently at each selected position and identically across all four copies. With probability $1/4$, the net coefficient of $x$ vanishes; otherwise it remains invertible and commutes with $T$.

With controls at $n$ distinct positions on each arm of one factor, a single vanishing coefficient removes that arm's endpoint restriction, leaving all offsets to the right starting from zero. Dropping the corresponding constraints from Eq.~\eqref{eq:step} and summing the phases $\zeta^{uvw}$---using $e_i=1$ for twists and $e_i=0$ for the reference---gives exact weights for $k=0,1,2,3$ disconnected arms: in common units $4^{-2\sum_iN_i-3}/3^6$, the reference weights are $7,11,15,15$ and the twisted weights are $1+\zeta,4,9,15$, respectively. With one attempt per arm, for instance, the ratio of the two means is $(77+9\zeta)/212$. For two independently controlled factors on $p=+1$, let $a_0=(3/4)^{3n}$ be the probability that a given factor has no disconnected arm. The imaginary part of the full expectation ratio conditioned on the controls is negative, zero, or positive according as neither, one, or both factors have a disconnected arm, with probabilities $a_0^2$, $2a_0(1-a_0)$, and $(1-a_0)^2$, respectively. Disconnecting all six arms simultaneously occurs only with probability $[1-(3/4)^n]^6$.

\subsection{Continuous controls}
We take $L=128$ and the positive fixed point dressed with two elementary stars of arm lengths $47,111,111$. At difference positions $1,3,\ldots,2n-1$ (indexed from zero), a control $C_x$ acts on the record left by $S_x\Ket{y}=\Ket{y-x}$. The transfer matrix below uses the composite $W_x=C_x S_x$ acting on $y$. The seeded draws generate these effective gates: $W_0=I$ and $W_{T^j1}=T^j U T^{-j}$ with an independent Haar matrix $U\in U(4)$ at each selected position. Since $S_{T^j1}=T^j S_1 T^{-j}$, right invariance of Haar measure gives $C_x=W_x S_x^\dagger$ the same law, but sampling the added controls with the same seed would give different realizations. This finite test uses known positions and encoding, unlike the general recovery protocol.

In a replica pair at source offset $d$, summing over the source and its right neighbor pairs opposite orientations into squared matrix elements, yielding the stochastic transfer matrix
\begin{equation}
 P_{dd'}=\frac1{16}\sum_{x,y\in H}
 \left|(W_{x+d}^\dagger W_x)_{y+d',y}\right|^2 .
\end{equation}
The intervening ordinary differences preserve the offset and restore a free uniform base label before the next random gate. In the product of the transfer matrices in arm order, zero remains an absorbing offset, while the remaining rows are cyclic relabelings of one another. For a nonzero initial offset, let $v$ be row one of the product. Because both replica pairs share the same control draw, summing over the final offset gives $\sum_j v_j^2$ when initial and required rotations agree and $\sum_jv_jv_{Tj}$ when they differ (the inverse rotation gives the same sum); zero offsets carry weight one. Substituting these weights for the three hard conditions of Eq.~\eqref{eq:step}, summing all $3^3$ steps and their phases, multiplying the two factors before taking the ratio, and including the bare $\zeta$ yields the exact conditional expectation ratio $m=\Omega/s$ for each realization.

\begin{center}
\small
\begin{tabular}{@{}rrrrr@{}}
\toprule
$n$&Gates&Right sign&Error $\le0.1$&Error $\le0.01$\\
\midrule
0&0&0&0&0\\
1&6&4096&1423&0\\
2&12&4096&4096&3762\\
3&18&4096&4096&4096\\
4&24&4096&4096&4096\\
6&36&4096&4096&4096\\
8&48&4096&4096&4096\\
12&72&4096&4096&4096\\
16&96&4096&4096&4096\\
20&120&4096&4096&4096\\
\bottomrule
\end{tabular}
\end{center}
All rows use prefixes of the same 4096 independent control sequences. Gates are counted per copy. At each new position we draw independent standard normal arrays of shape $(4096,2,3,4,4)$, first the real parts and then the imaginary parts (NumPy default generator, seed 650917). The axes index sequence, star, arm, row and column. Complex QR with diagonal phases corrected gives the Haar unitaries~\cite{Mezzadri2007Haar}. The last three columns count circuits for which $\operatorname{Im}m>0$, $|m-\zeta|\le0.1$, or $|m-\zeta|\le0.01$, respectively, for the conditional ratio evaluated in double precision. They are not single-shot outcomes. Hoeffding's inequality~\cite{DRXHOEFF1963} and a union bound give a simultaneous 95\% half-width of 0.030 across the 30 frequencies.